\documentclass[a4paper,11pt]{article}
\usepackage{pos}
\usepackage{graphicx}
\usepackage{subcaption}

\title{Online Trigger Studies for ALICE FoCal}

\author*[a]{Mauro R. Cosentino for the ALICE Collaboration}

\affiliation[a]{Universidade Federal do ABC,\\
  Avenida dos Estados, 5001, Santo André, Brazil}

\emailAdd{mcosenti@cern.ch}

\abstract{The Forward Calorimeter (FoCal) is an upgrade to the ALICE experiment at the LHC, currently under construction, designed to measure forward direct photons and neutral mesons with high precision, providing unique sensitivity to small-$x$ QCD dynamics and gluon saturation. It combines a highly granular electromagnetic calorimeter with a hadronic calorimeter, enabling excellent photon identification but making the detector sensitive to high particle occupancies.

To achieve its physics goals under the high interaction rates expected in Run 4, it is interesting to investigate the possibility of implementing an efficient online trigger capable of reducing busy violations caused by pixel layer saturation in high-multiplicity events. This poster presents simulation studies of trigger strategies to mitigate these effects, demonstrating that an optimized online trigger is crucial for maximizing the detector's physics potential.}

\FullConference{43rd International Conference on High Energy Physics (ICHEP 2026)\\
30 July  to 5 August , 2026\\
Natal, Brazil\\}

\begin{document}
\maketitle

\section{Motivation}

The electromagnetic Forward Calorimeter (FoCal-E) \cite{bib:tdr} (Figure \ref{fig:module}), covering $3.2<\eta<5.8$, is designed for precision measurements of forward direct photons and neutral mesons, achieving <5\% relative energy resolution and 1 mm spatial resolution with high-granularity (HG) pixel layers. However, their fine segmentation challenges online data taking. A complete HG readout requires up to 10 $\mu$s, while the expected LHC Run 4 interaction rate is 1 MHz (one interaction every 1 $\mu$s). Signals from multiple collisions therefore accumulate within a single readout window, increasing detector occupancy. In high-multiplicity events, this can saturate the pixel readout, causing busy violations that reduce data-taking efficiency. An efficient online trigger is therefore essential to reject such events and maximize the FoCal physics reach.

\section{Trigger design}

\begin{figure}[htbp]
  \centering
  \begin{subfigure}[b]{0.40\textwidth}
    \centering
    \includegraphics[width=\textwidth, height=0.2\textheight, keepaspectratio]{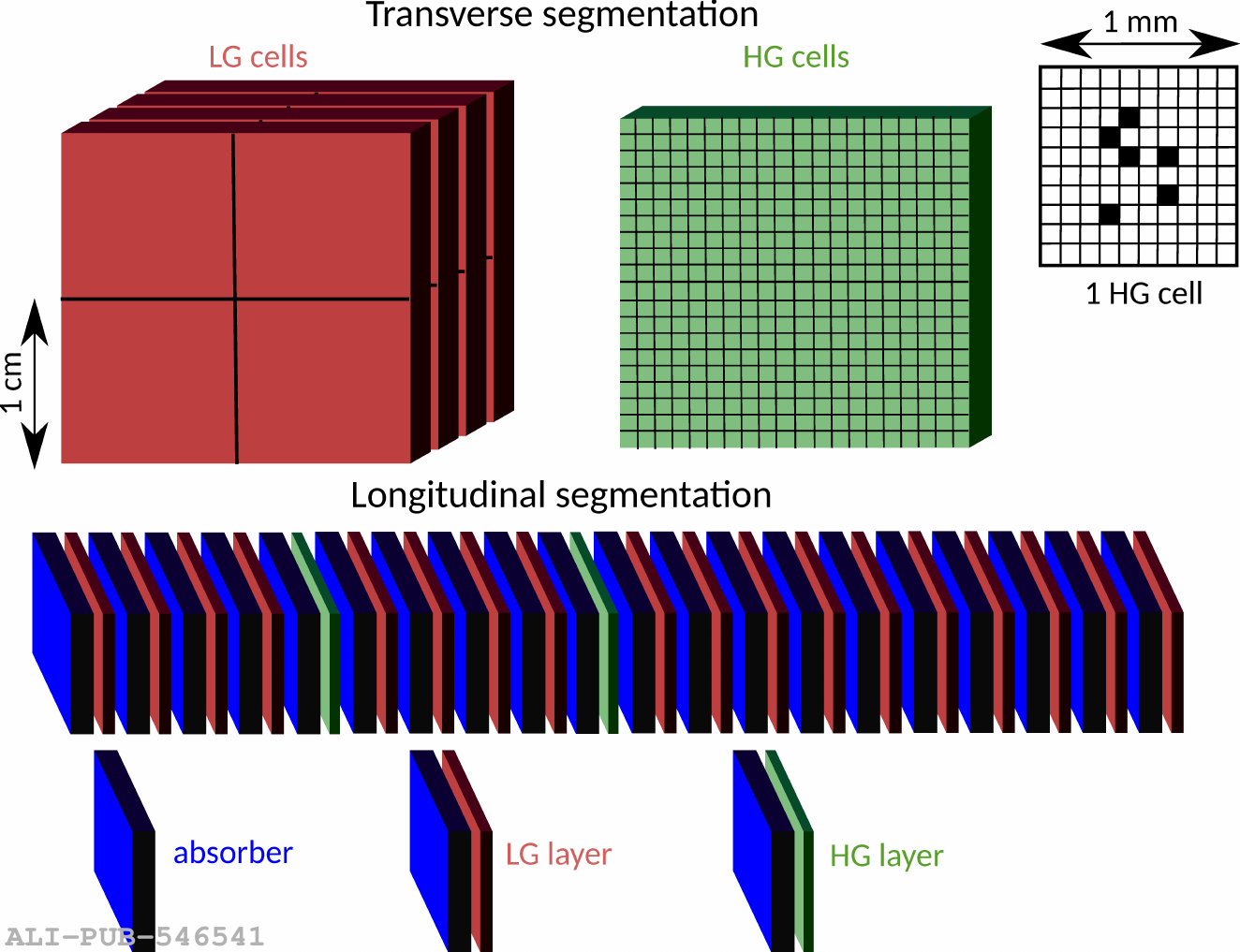}
    \caption{schematic view of one FOCAL-E module\cite{bib:tdr}}
    \label{fig:module}
  \end{subfigure}
  \hskip 0.5cm 
  \begin{subfigure}[b]{0.35\textwidth}
    \centering
    \includegraphics[width=\textwidth, height=0.2\textheight, keepaspectratio]{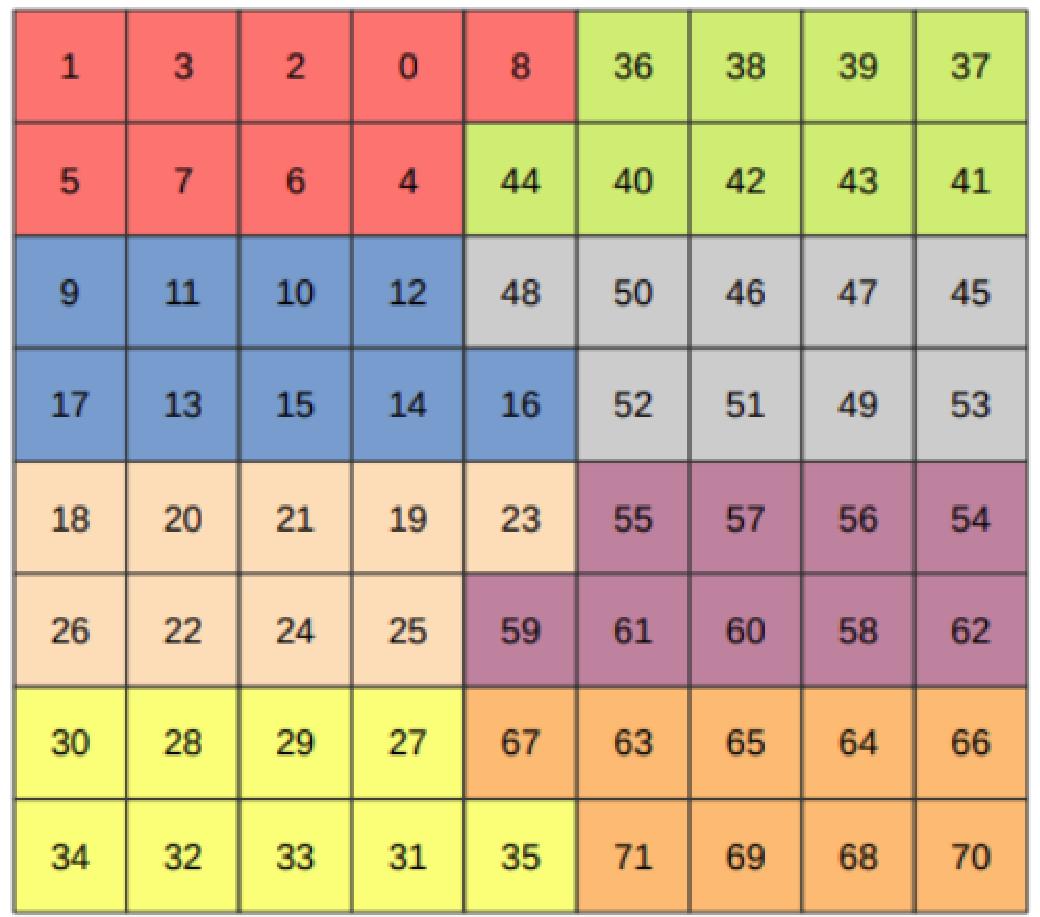}
    \caption{Patches within one layer Sensor\cite{bib:tdr}}
    \label{fig:patches}
  \end{subfigure}
  \caption{View of a FoCal-E module and one of its PAD (LG) sensors.}
\end{figure}

FoCal includes two high-granularity (HG) pixel layers at sampling layers 5 and 10 (Fig. \ref{fig:module}). Since HG readout takes up to 10 $\mu$s, the trigger must rely on faster detector information. We therefore investigate the low-granularity (LG) pad layer immediately upstream of the second HG layer as a trigger detector. Unlike the pixel layers, the LG pads operate at the full LHC interaction rate of 1 MHz, enabling a trigger decision for every bunch crossing. Electromagnetic showers from energetic photons deposit more energy in this layer than background events. The trigger applies a minimum energy threshold on the LG layer to identify photon candidates and initiate HG readout. Simulations are used to evaluate different thresholds to optimize signal efficiency while suppressing high-occupancy background events that may cause busy violations.

\section{Simulation}

Trigger logic uses the LG pad layer geometry: 1$\times$1 cm$^2$ pads grouped into 5+4 pad patches (9 pads each), as shown in Fig. \ref{fig:patches}. Decisions occur at patch level based on deposited energy above a configurable threshold. Performance is evaluated with full pp (Pythia) and p\textendash{}Pb (HIJING) events, transported through the full FoCal geometry via Geant3 in AliPhysics. Pixel saturation is estimated from patch occupancy per $\eta$ segment, for single events or ten consecutive events (max HG readout time). Occupancy is activated patches over total. Two trigger definitions are compared: patches with any energy ($E > 0$) versus those with $E > E_{th}$.

\section{Results}

\begin{figure}
    \centering
    \includegraphics[width=0.9\linewidth]{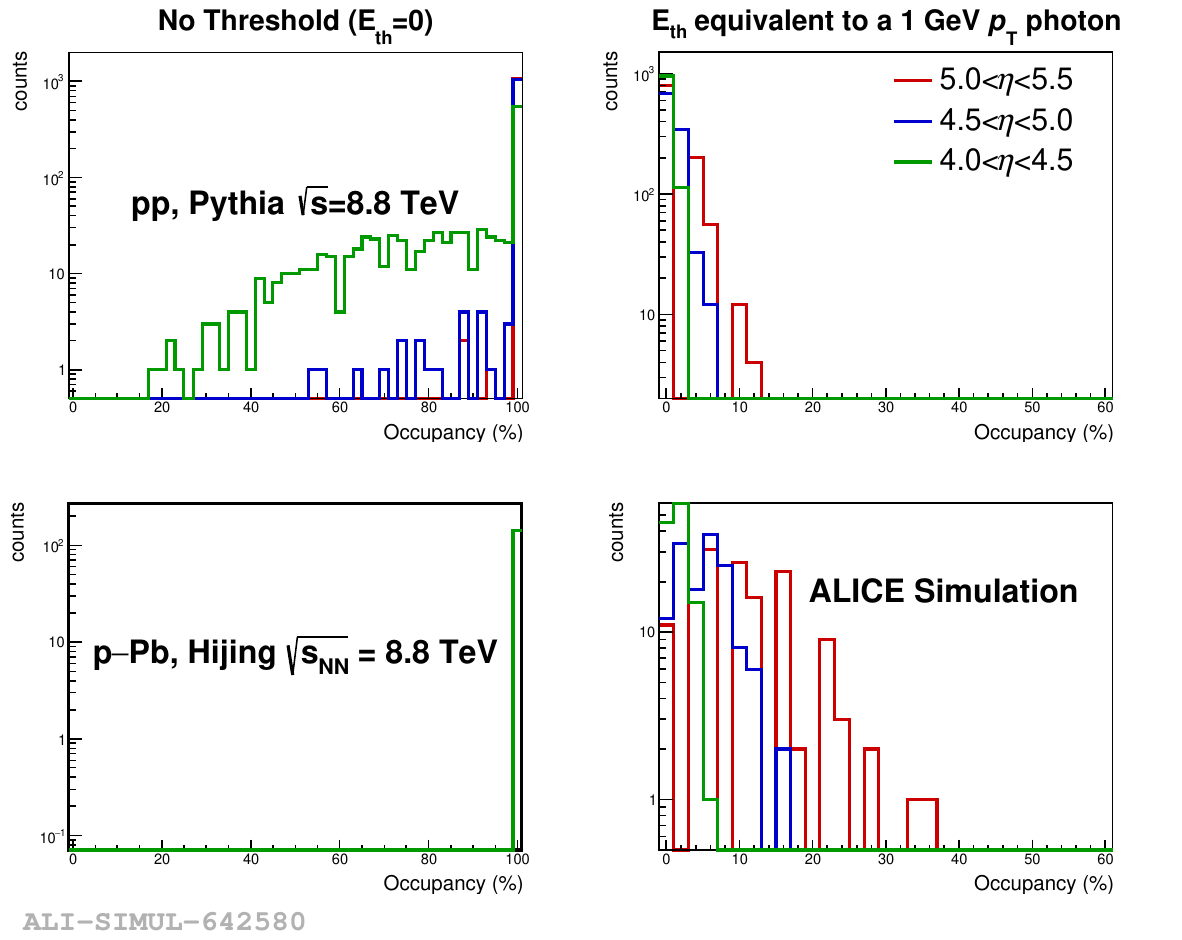}
    \caption{Occupancy levels for a time window of 10 pp or p\textendash{}Pb collisions, as a function of $\eta$, with and without a PAD trigger.}
    \label{fig:occupancy}
\end{figure}

The main results of the simulation are presented in Fig. \ref{fig:occupancy}. The figure shows patch occupancy for 10 pp collisions (upper row) and for 10 p\textendash{}Pb (lower row), without any triggering on the left and on the right with a trigger considering only patches with $E > E_{th}$, where $E_{th}$ is calibrated to a $p_{\rm T}$= 1 GeV/c photon. The results show that, even for pp collisions, there is a significant amount of saturation in the occupancy, especially in higher values of $\eta$. 
However, when applying a trigger with a moderate threshold, saturation of the occupancy is essentially removed, even for the higher $\eta$ intervals and higher multiplicity (p\textendash{}Pb) collisions.

\vspace{0.5cm}
\noindent\textbf{Acknowledgments}: This work was supported by FAPESP grant number 2022/05804-0.


\begin{thebibliography}{99}
\bibitem{bib:tdr} Technical Design Report of the ALICE Forward Calorimeter (FoCal) - CERN-LHCC-2024-004 ; ALICE-TDR-022

\end{thebibliography}
\end{document}